\documentclass[aps,prd,twocolumn,superscriptaddress,nofootinbib,10pt]{revtex4-2}
\usepackage{amsmath,amssymb,xcolor,booktabs}
\usepackage{pgfplots}
\usepgfplotslibrary{groupplots}
\pgfplotsset{compat=1.16}
\usepackage[colorlinks=true,linkcolor=blue!50!black,citecolor=blue!50!black,urlcolor=blue!50!black]{hyperref}
\newcommand{\dd}{\mathrm{d}}
\pgfplotsset{every axis/.append style={font=\footnotesize,tick label style={font=\scriptsize},label style={font=\scriptsize},legend style={font=\tiny,draw=none,fill=none},grid=major,grid style={gray!25}}}
\begin{document}
\title{Past completeness of inflation without an inflaton on closed spatial sections}
\author{Rikpratik Sengupta}
\affiliation{Department of Physics, Indian Institute of Technology Kanpur, Kalyanpur 208016, India}

\begin{abstract}
Inflation without an inflaton, in which de Sitter gravitons generate the curvature perturbation, has been formulated on a spatially flat chart. We show that flat and open Friedmann backgrounds obeying the null energy condition are past incomplete, with an explicit bound on the affine length of past directed geodesics. A closed background with a de Sitter neck that is symmetric under time reflection is complete and curvature bounded when its expanding branch never stops, so that an initial singularity exists if and only if a final one does, and the observed matter and cosmological constant satisfy this with a margin of about 250. The graviton modes on the three sphere are obtained exactly and are even in conformal time. The tensor spectrum is multiplied by $(n^2-4)/(n^2-1)$, and the zero shear scalar potential, the ultraviolet dominated Poisson potential of the graviton stress, by $n^4/[(n^2-1)(n^2-4)]$, which we confirm on exact harmonics including the absolute amplitude. Curvature data require at least 61.2 e-folds between the neck and the end of inflation, and the quantum break time of de Sitter space limits the duration to about 95 to 114 e-folds for an order one depletion coefficient.
\end{abstract}
\maketitle

\section{Introduction}
Whether the universe had a beginning is posed most sharply in a model that contains only gravity and a cosmological constant. Inflation without an inflaton is such a model \cite{IWI1}. The expansion is exact de Sitter space in Einstein gravity, tensor perturbations arise from quantum vacuum fluctuations, and the scalar perturbation that seeds structure is produced at second order by pairs of gravitons. Subsequent work has computed the scalar spectrum and its dependence on the scale of inflation \cite{IWI2}, the non-Gaussian signature \cite{IWI3}, the origin of the red tilt through a slow drift of the Hubble rate \cite{IWI4}, and the exit from de Sitter space through a depleting vacuum energy, together with the physical curvature perturbation \cite{IWI5}. All of this is formulated on a spatially flat expanding chart, and the structure of the past is not addressed.

The question has a precise classical content. The theorem of Borde, Guth and Vilenkin states that a spacetime whose expansion rate averaged along a past directed geodesic is positive cannot be geodesically complete to the past \cite{BGV}. It is known that this can be evaded, by an emergent past that is asymptotically static \cite{EM,EMT}, by a time reflection construction \cite{AG1,AG2}, by closed spatial sections \cite{BE}, and that flat and open Friedmann spacetimes that are null complete must violate the averaged null energy condition, whereas closed spacetimes admit complete solutions that satisfy it, with global de Sitter space as the canonical example \cite{BE}. The consequences of closed spatial sections for the inflationary spectra have also been studied \cite{BGY,EG}. What has not been done, to our knowledge, is to ask what these results imply for inflation without an inflaton, whose graviton sector is exactly solvable on the three sphere and whose scalar sector is generated by the graviton stress. We do so, and obtain the following.

Flat and open backgrounds obeying the null energy condition are past incomplete with an explicit bound on the affine length, which for the drifting background of the scenario is exact (Sec.~II). A closed background with a de Sitter neck is complete and regular under the dominant energy condition provided the expansion after the neck never stops, and when the neck is symmetric under time reflection an initial singularity exists if and only if a final one does, the observed content satisfying the condition by a margin of about 250 (Sec.~III). The graviton modes on the three sphere are exact and are even in conformal time, which realises the reflection symmetry, and the tensor spectrum acquires the factor $(n^2-4)/(n^2-1)$ (Sec.~IV). The zero shear scalar potential is the ultraviolet dominated Poisson potential of the graviton stress, and on the closed slicing it acquires $n^4/[(n^2-1)(n^2-4)]$; we show that the potential tends to zero at late times on the three sphere as in the flat case and test the scaling on exact tensor harmonics numerically, including the absolute amplitude (Sec.~V). The curvature data, the exact curvature identity, and the quantum break time of de Sitter space then confine the duration of the de Sitter phase (Sec.~VI). Units are $8\pi G=1$ except where the Planck mass $m_{\rm pl}=G^{-1/2}$ is written, as in Refs.~\cite{IWI2,IWI4,IWI5}.

\section{Flat and open backgrounds}
Take $\dd s^2=-\dd t^2+a^2\gamma_{ij}\dd x^i\dd x^j$ with $\gamma_{ij}$ of constant curvature $k=0,\pm1$ on a space form or a compact quotient, sourced by the expectation value of a conserved stress energy $\mathrm{diag}(-\rho,p,p,p)$. The Einstein equations give
\begin{equation}
H^2=\frac\rho3-\frac k{a^2},\qquad \frac{\ddot a}a=-\frac{\rho+3p}6,\qquad \dot H=-\frac{\rho+p}2+\frac k{a^2},
\label{eq:fried}
\end{equation}
where the third follows from differentiating the first with $\dot\rho=-3H(\rho+p)$ whenever $H\neq0$. The spatial and mixed sectional curvatures are $\rho/3$ and $-(\rho+3p)/6$, so the curvature is bounded if and only if $\rho$ and $p$ are. A geodesic with $-g_{\mu\nu}\dot x^\mu\dot x^\nu=\varepsilon$ ($\varepsilon=1$ timelike, $0$ null) conserves $p^2=a^4\gamma_{ij}\dot x^i\dot x^j$: the spatial Euler Lagrange equations are $\tfrac{\dd}{\dd\lambda}(a^2\gamma_{ij}\dot x^j)=\tfrac12a^2\partial_i\gamma_{jk}\dot x^j\dot x^k$, and with $\dd\sigma=\dd\lambda/a^2$ they become the geodesic equation of $\gamma$ in affine parameter $\sigma$. The normalisation then gives
\begin{equation}
\dot t^2=\varepsilon+p^2/a^2 .
\label{eq:tdot}
\end{equation}
For $k\le0$ and $\rho>0$, $H^2\ge\rho/3>0$, so $H$ cannot change sign. If the null energy condition (NEC) $\rho+p\ge0$ holds then $\dot H\le0$, and a universe that expands at some time $t_0$ with $H_0>0$ has $H\ge H_0$ at all earlier times and $a\le a_0e^{-H_0(t_0-t)}$. Equation~(\ref{eq:tdot}) gives $\dd t/\dd\lambda\ge p/a$ and therefore bounds the affine length of every past directed causal geodesic with $p\neq0$,
\begin{equation}
\Delta\lambda\le\frac1p\int_{-\infty}^{t_0}a\,\dd t\le\frac1{E_0H_0},\qquad E_0=\frac p{a(t_0)},
\label{eq:bound}
\end{equation}
where $E_0$ is the energy per unit mass, or the photon energy, measured by a comoving observer at $t_0$. If the maximal interval of $a(t)$ is finite to the past, comoving observers have finite proper time instead, so the spacetime is past incomplete in either case. This is the pointwise counterpart of the averaged statement of Ref.~\cite{BE}, with an explicit constant. For the drifting flat universe $a\propto(1+\epsilon H_0\tau)^{1/\epsilon}$, $\tau=t-t_0$, the substitution $s=1+\epsilon H_0\tau$ gives exactly $\Delta\lambda=1/[(1+\epsilon)E_0H_0]$, which approaches the bound as $\epsilon\to0$, and the singularity lies at proper time $1/(\epsilon H_0)\simeq114/H_0$ in the past for $\epsilon=0.00875$; numerical quadrature reproduces the exact value (0.991326 for $\epsilon=0.00875$). The NEC is necessary: $a=e^{t^2}$ has $\rho+p=-2\dot H=-4$ and is complete, since $\int a\,\dd t$ diverges at both ends.

In inflation without an inflaton the background has $\rho+p=-2\dot H=2\epsilon H^2$, and the observed tilt fixes $\epsilon\simeq0.0088$ through $n_s-1=-4\epsilon$ \cite{IWI4}, so the NEC holds in the observable window and the pure de Sitter phase before depletion has $\epsilon=0$. If the NEC also holds in the unobserved past, Eq.~(\ref{eq:bound}) shows that the flat description is past incomplete. Incompleteness does not forbid extension: the flat chart of de Sitter space is the half of global de Sitter space bounded by a null surface, which null geodesics reach at the finite affine parameter $e^{Ht_0}/(pH)$. What follows is that no flat or open Friedmann spacetime obeying the NEC can be the complete description, and that a completion must have closed spatial sections, abandon homogeneity, or violate the NEC. The scenario as formulated invokes neither of the latter two.

\section{Closed backgrounds with a neck}
For $k=+1$ let $F(a)=\dot a^2=a^2\rho/3-1$, so that $\ddot a=F'/2$. At a turning point $\rho=3/a_n^2$, and if it is a strict minimum of the scale factor then $\rho+3p<0$ there, so with the NEC the equation of state lies in $-1\le w<-1/3$. Radiation, dust, and any source obeying the strong energy condition for all time cannot bounce a closed universe, since $\ddot a\le0$ would make $a>0$ concave on the real line and hence constant. De Sitter space, with $\rho+3p=-2\rho$ and $a=H^{-1}\cosh Ht$, is the natural neck.

\begin{figure*}[t]
\centering
\begin{tikzpicture}
\begin{groupplot}[group style={group size=3 by 1,horizontal sep=1.55cm},width=0.34\textwidth,height=0.25\textwidth]
\nextgroupplot[xlabel={$Ht$},ylabel={$a/a_n$},ymode=log,legend pos=south east,ymin=0.8,ymax=2000]
\addplot[blue,thick] coordinates {(-7,467.968) (-6.8,386.952) (-6.6,319.861) (-6.4,264.319) (-6.2,218.351) (-6,180.321) (-5.8,148.866) (-5.6,122.859) (-5.4,101.363) (-5.2,83.6012) (-5,68.9298) (-4.8,56.8151) (-4.6,46.8148) (-4.4,38.5627) (-4.2,31.7557) (-4,26.1426) (-3.8,21.5158) (-3.6,17.7035) (-3.4,14.5637) (-3.2,11.9791) (-3,9.85257) (-2.8,8.10421) (-2.6,6.66796) (-2.4,5.48937) (-2.2,4.52364) (-2,3.73392) (-1.8,3.08997) (-1.6,2.56705) (-1.4,2.14502) (-1.2,1.80757) (-1,1.54162) (-0.8,1.33684) (-0.6,1.18528) (-0.4,1.08104) (-0.2,1.02006) (-0,1) (0.2,1.02006) (0.4,1.08104) (0.6,1.18528) (0.8,1.33684) (1,1.54162) (1.2,1.80757) (1.4,2.14502) (1.6,2.56705) (1.8,3.08997) (2,3.73392) (2.2,4.52364) (2.4,5.48937) (2.6,6.66796) (2.8,8.10421) (3,9.85257) (3.2,11.9791) (3.4,14.5637) (3.6,17.7035) (3.8,21.5158) (4,26.1426) (4.2,31.7557) (4.4,38.5627) (4.6,46.8148) (4.8,56.8151) (5,68.9298) (5.2,83.6012) (5.4,101.363) (5.6,122.859) (5.8,148.866) (6,180.321) (6.2,218.351) (6.4,264.319) (6.6,319.861) (6.8,386.952) (7,467.968)};
\addplot[red,dashed,thick] coordinates {(-7,548.317) (-6.75,427.03) (-6.5,332.572) (-6.25,259.007) (-6,201.716) (-5.75,157.097) (-5.5,122.348) (-5.25,95.2858) (-5,74.2099) (-4.75,57.7965) (-4.5,45.0141) (-4.25,35.0598) (-4,27.3082) (-3.75,21.2723) (-3.5,16.5728) (-3.25,12.9146) (-3,10.0677) (-2.75,7.85328) (-2.5,6.13229) (-2.25,4.79657) (-2,3.7622) (-1.75,2.96419) (-1.5,2.35241) (-1.25,1.88842) (-1,1.54308) (-0.75,1.29468) (-0.5,1.12763) (-0.25,1.03141) (0,1) (0.25,1.03141) (0.5,1.12763) (0.75,1.29468) (1,1.54308) (1.25,1.88842) (1.5,2.35241) (1.75,2.96419) (2,3.7622) (2.25,4.79657) (2.5,6.13229) (2.75,7.85328) (3,10.0677) (3.25,12.9146) (3.5,16.5728) (3.75,21.2723) (4,27.3082) (4.25,35.0598) (4.5,45.0141) (4.75,57.7965) (5,74.2099) (5.25,95.2858) (5.5,122.348) (5.75,157.097) (6,201.716) (6.25,259.007) (6.5,332.572) (6.75,427.03) (7,548.317)};
\legend{depleting neck,$\cosh Ht$}
\nextgroupplot[xlabel={$N=\ln(a/a_n)$},ylabel={$\epsilon=-\dot H/H^2$},xmin=0,xmax=25,ymin=0,ymax=0.012]
\addplot[blue,thick,mark=*,mark size=0.8pt] coordinates {(0.0931182,0.00271938) (0.158284,0.00410109) (0.237535,0.00536151) (0.328783,0.00639516) (0.429999,0.00717699) (0.539326,0.00773254) (0.65514,0.0081086) (0.776064,0.00835379) (1.02893,0.00860528) (1.15922,0.00866387) (1.42464,0.00872007) (1.694,0.00873976) (1.96539,0.00874653) (2.23769,0.00874883) (2.64648,0.00874977) (3.05473,0.00874995) (3.59739,0.00874999) (4.13774,0.00875) (4.67564,0.00875) (5.3445,0.00875) (6.14202,0.00875) (6.93402,0.00875) (7.98156,0.00875) (9.01957,0.00875) (10.1762,0.00875) (11.5741,0.00875) (13.0799,0.00875) (14.8119,0.00875) (16.6389,0.00875) (18.6748,0.00875) (21.0245,0.00875) (23.5546,0.00875) (26.3633,0.00875) (29.4292,0.00875) (32.8352,0.00875) (36.4479,0.00875)};
\addplot[black,dashed] coordinates {(0,0.00875) (25,0.00875)};
\nextgroupplot[xlabel={$a/a_n$},ylabel={$F(a)$},xmin=0.3,xmax=2.6,ymin=-1,ymax=4,legend pos=north east]
\addplot[blue,thick] coordinates {(0.3,-0.91) (0.338983,-0.88509) (0.377966,-0.857142) (0.416949,-0.826153) (0.455932,-0.792126) (0.494915,-0.755059) (0.533898,-0.714953) (0.572881,-0.671807) (0.611864,-0.625622) (0.650847,-0.576398) (0.689831,-0.524134) (0.728814,-0.468831) (0.767797,-0.410488) (0.80678,-0.349107) (0.845763,-0.284685) (0.884746,-0.217225) (0.923729,-0.146725) (0.962712,-0.0731859) (1.00169,0.0033927) (1.04068,0.0830106) (1.07966,0.165668) (1.11864,0.251365) (1.15763,0.340101) (1.19661,0.431876) (1.23559,0.526691) (1.27458,0.624545) (1.31356,0.725438) (1.35254,0.829371) (1.39153,0.936343) (1.43051,1.04635) (1.46949,1.15941) (1.50847,1.2755) (1.54746,1.39463) (1.58644,1.51679) (1.62542,1.642) (1.66441,1.77025) (1.70339,1.90154) (1.74237,2.03586) (1.78136,2.17323) (1.82034,2.31363) (1.85932,2.45708) (1.89831,2.60356) (1.93729,2.75309) (1.97627,2.90565) (2.01525,3.06125) (2.05424,3.21989) (2.09322,3.38157) (2.1322,3.54629) (2.17119,3.71405) (2.21017,3.88485) (2.24915,4.05869) (2.28814,4.23556) (2.32712,4.41548) (2.3661,4.59844) (2.40508,4.78443) (2.44407,4.97347) (2.48305,5.16554) (2.52203,5.36065) (2.56102,5.55881) (2.6,5.76)};
\addplot[red,thick] coordinates {(0.3,0.637) (0.338983,0.58506) (0.377966,0.533171) (0.416949,0.481689) (0.455932,0.43097) (0.494915,0.381369) (0.533898,0.333241) (0.572881,0.286941) (0.611864,0.242826) (0.650847,0.201251) (0.689831,0.16257) (0.728814,0.127141) (0.767797,0.0953168) (0.80678,0.0674545) (0.845763,0.0439091) (0.884746,0.0250361) (0.923729,0.0111909) (0.962712,0.00272896) (1.00169,5.75034e-06) (1.04068,0.0033767) (1.07966,0.0131973) (1.11864,0.0298229) (1.15763,0.0536091) (1.19661,0.0849112) (1.23559,0.124085) (1.27458,0.171485) (1.31356,0.227468) (1.35254,0.292388) (1.39153,0.366602) (1.43051,0.450464) (1.46949,0.544331) (1.50847,0.648557) (1.54746,0.763498) (1.58644,0.88951) (1.62542,1.02695) (1.66441,1.17617) (1.70339,1.33752) (1.74237,1.51137) (1.78136,1.69807) (1.82034,1.89796) (1.85932,2.11142) (1.89831,2.33879) (1.93729,2.58043) (1.97627,2.8367) (2.01525,3.10795) (2.05424,3.39453) (2.09322,3.6968) (2.1322,4.01512) (2.17119,4.34985) (2.21017,4.70133) (2.24915,5.06992) (2.28814,5.45598) (2.32712,5.85987) (2.3661,6.28193) (2.40508,6.72253) (2.44407,7.18202) (2.48305,7.66076) (2.52203,8.1591) (2.56102,8.67739) (2.6,9.216)};
\addplot[green!50!black,thick] coordinates {(0.3,11.1111) (0.338983,8.7025) (0.377966,6.99994) (0.416949,5.7522) (0.455932,4.8106) (0.494915,4.08261) (0.533898,3.50819) (0.572881,3.04699) (0.611864,2.6711) (0.650847,2.3607) (0.689831,2.10143) (0.728814,1.88264) (0.767797,1.69632) (0.80678,1.53635) (0.845763,1.39799) (0.884746,1.27751) (0.923729,1.17196) (0.962712,1.07896) (1.00169,0.996619) (1.04068,0.923352) (1.07966,0.857877) (1.11864,0.799128) (1.15763,0.746213) (1.19661,0.698385) (1.23559,0.655012) (1.27458,0.615557) (1.31356,0.579563) (1.35254,0.546636) (1.39153,0.516437) (1.43051,0.488674) (1.46949,0.46309) (1.50847,0.439465) (1.54746,0.417602) (1.58644,0.397331) (1.62542,0.378501) (1.66441,0.360978) (1.70339,0.344645) (1.74237,0.329396) (1.78136,0.315136) (1.82034,0.301783) (1.85932,0.289262) (1.89831,0.277503) (1.93729,0.266447) (1.97627,0.256039) (2.01525,0.24623) (2.05424,0.236973) (2.09322,0.228229) (2.1322,0.21996) (2.17119,0.212132) (2.21017,0.204715) (2.24915,0.19768) (2.28814,0.191001) (2.32712,0.184656) (2.3661,0.178621) (2.40508,0.172878) (2.44407,0.167407) (2.48305,0.162192) (2.52203,0.157217) (2.56102,0.152467) (2.6,0.147929)};
\addplot[black] coordinates {(0.3,0) (2.6,0)};
\legend{simple zero,double zero,no zero}
\end{groupplot}
\end{tikzpicture}
\caption{Left: scale factor through the closed neck for the depleting background of Sec.~III ($g=0.0175$, $w=1/3$) compared with $\cosh Ht$. Middle: $\epsilon$ approaches $g/2=0.00875$ within a few e-folds. Right: $\dot a^2=F(a)$ near a zero: a simple zero is a bounce ($F=x^2-1$), a double zero an asymptotically static past ($F=(x-1)^2(x+1)$), and no zero with $\rho\to\infty$ a singular past ($F=x^{-2}$).}
\label{fig:neck}
\end{figure*}
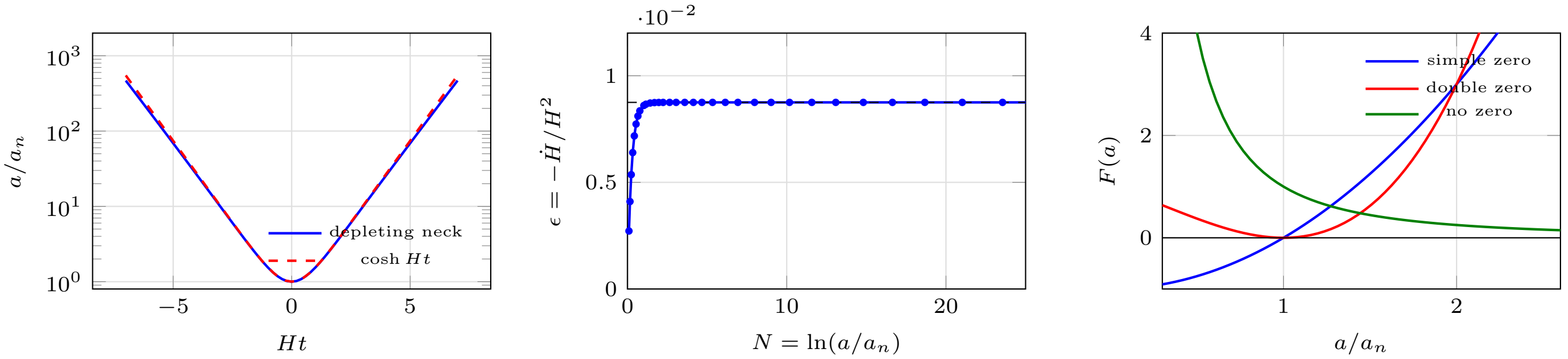

Completeness follows from a lower bound on the scale factor. Let the spatial section be compact and let $a(t)\ge a_*>0$ be defined for all $t$ with $\dot a$ locally Lipschitz. The Christoffel symbols $a\dot a\gamma_{ij}$ and $H\delta^i{}_j$ are then locally Lipschitz, geodesics are unique, and an inextendible geodesic with a finite affine endpoint leaves every compact subset of the tangent bundle \cite{HE}. By Eq.~(\ref{eq:tdot}), $|\dot t|\le\sqrt{\varepsilon+p^2/a_*^2}$ and $\gamma_{ij}\dot x^i\dot x^j\le p^2/a_*^4$, so over a finite affine range $t$, $x$ and the velocity remain in a compact set, a contradiction. The spacetime is complete in both directions. The bound on $a$ is supplied by the dominant energy condition $\rho\ge|p|$ and a neck. Let $\dot a(0)=0$ and $H>0$ for $t>0$. Then $\dot\rho=-3H(\rho+p)\le0$ gives $\rho\le\rho_n=3/a_n^2$, so $H^2\le\rho_n/3$, $a$ cannot diverge in finite time, $a\ge a_n$, and every curvature component is bounded by $2/a_n^2$, the spatial ones by $\rho/3\le1/a_n^2$ and the mixed ones by $|\rho+3p|/6\le2/a_n^2$. With well posed matter equations the branch extends to all $t>0$, complete and regular. A past that is asymptotically static, which occurs when $F$ has a double zero since $\int\dd a/\sqrt F$ then diverges, is also complete, whereas a source with $\rho\to\infty$ at small $a$ leaves $F>0$ down to $a=0$ and is singular (Fig.~\ref{fig:neck}).

If the scale factor and the source are even about the neck, $t\mapsto-t$ is an isometry and the spacetime is past complete if and only if it is future complete. If the expanding branch instead reaches a maximum and the strong energy condition holds afterwards, then $\ddot a\le0$ and $a$ reaches zero in finite proper time, so the future ends in a crunch and by reflection the past has a singularity. For a time symmetric neck an initial singularity is therefore present if and only if a final one is. During the accelerated phase $F'=2\ddot a>0$, so $F$ cannot vanish before the end of inflation. Afterwards, with radiation, matter and a cosmological constant, $\Omega_r+\Omega_m+\Omega_\Lambda=1+\Omega_{k0}$ with $\Omega_{k0}=(a_0H_0)^{-2}$ and $x=a/a_0$,
\begin{equation}
\frac F{(a_0H_0)^2}=\frac{\Omega_r}{x^2}+\frac{\Omega_m}x+\Omega_\Lambda x^2-\Omega_{k0}\ge\frac{3\,\Omega_m^{2/3}\Omega_\Lambda^{1/3}}{2^{2/3}}-\Omega_{k0},
\label{eq:crit}
\end{equation}
by dropping the radiation term and minimising at $x^3=\Omega_m/2\Omega_\Lambda$. For $\Omega_m=0.315$ the right side is $0.771-\Omega_{k0}$, and the numerical minimum including radiation ($\Omega_r=9.2\times10^{-5}$) is $0.7696$ at $\Omega_{k0}=0.003$ and reaches zero only at $\Omega_{k0}=1.05$. Planck with lensing and baryon acoustic oscillations gives $\Omega_K=0.0007\pm0.0037$ at 95\% \cite{Planck}, so $\Omega_{k0}<0.0030$ on the closed side and the margin is about 250. The beginning is thus tied to the fate of dark energy: if it decayed so that $a^2\rho<3$ at some later $a$, and the strong energy condition then held, the symmetric closed universe would be singular in both directions. Only the neck, the energy conditions and the symmetry enter this statement.

To exhibit a neck in a depleting background we use the law adopted for the exit analysis of the scenario \cite{IWI5}, in which a vacuum energy $\rho_v$ decays at the rate $q=gH\rho_v$ into a sink obeying $\dot\rho_s+3(1+w)H\rho_s=q$, and which for constant $g<2$ and $w>-1/3$ approaches the flat space fixed point $\epsilon=g/2$. Because $H$ enters linearly, the equations in $\ln a$ do not contain $H$, so the solution is the same function of $a$ on both sides of the neck. With $\rho_s(a_n)=0$, $x=a/a_n$ and $\kappa=g/[3(1+w)-g]$, $\rho_v=\rho_nx^{-g}$, $\rho_s=\rho_n\kappa(x^{-g}-x^{-3(1+w)})$ and
\begin{equation}
F(x)=(1+\kappa)x^{2-g}-\kappa\,x^{2-3(1+w)}-1 ,
\label{eq:Fex}
\end{equation}
with $F(1)=0$, $F'(1)=2$ and $F'(x)=(2-g)(1+\kappa)x^{1-g}+\kappa[3(1+w)-2]x^{1-3(1+w)}>0$ for $x>1$. The neck is a simple zero and the bounce is smooth. The fixed point follows from $\dd\ln r/\dd N=g/r+g-3(1+w)$ for $r=\rho_s/\rho_v$, whose root $r_*=g/[3(1+w)-g]$ is stable and gives $\epsilon=\tfrac32(1+w)r_*/(1+r_*)=g/2$. We integrated $(a,\dot a,\rho_v,\rho_s)$ with $\ddot a=(a/6)[2\rho_v-(1+3w)\rho_s]$ by an eighth order Runge Kutta method at relative tolerance $10^{-11}$ from the neck $(1,0,3,0)$ in both directions. The Friedmann constraint is preserved to $1.4\times10^{-14}$, $\epsilon(N=5,10,30,59)=0.00875$ to $10^{-9}$, $H^2/H_n^2=0.358$ at $N=59$ against $e^{-gN}=0.356$, and $aH$ equals $e^{(1-\epsilon)N}$ to $0.3\%$ (Fig.~\ref{fig:neck}). As an independent test of the completeness argument that does not use the conserved momentum, five geodesics (timelike with $p=0,0.5,5$ and null with $p=1,10$) were integrated backward through this neck in the embedding formulation $x\in S^3\subset\mathbb R^4$, $\dd(a^2\dot x)/\dd\lambda=-a^2|\dot x|^2x$, $\ddot t=-a\dot a|\dot x|^2$. The quantity $p^2$ is conserved to $2.1\times10^{-10}$, $|x|^2-1$ stays below $1.4\times10^{-12}$, Eq.~(\ref{eq:tdot}) holds to $5.7\times10^{-11}$, and $\max|\dot t|=\sqrt{\varepsilon+p^2/a_n^2}$ is attained at the neck, as the completeness argument requires.

The neck tolerates radiation and shear within definite limits. With vacuum energy, radiation $R=\rho_ra^4/3$ and a leading order shear term $\Sigma/a^6$ in $H^2$, $F=H^2a^2+R/a^2+\Sigma/a^4-1$. For radiation alone the minimum is $2H\sqrt R-1$ at $a^4=R/H^2$, so a neck exists if and only if $\rho_r/\rho_v\le1/4$ at $a=1/H$. For shear alone $F'=0$ at $a_*^6=2\Sigma/H^2$ with $F_{\min}=\tfrac32H^2a_*^2-1$, so a neck exists if and only if $\Sigma H^4\le4/27$. Numerically $\min F$ changes sign at these values ($\pm2.0\times10^{-3}$ at $RH^2=1/4\pm10^{-3}$, and $+2.2\times10^{-3}$, $-2.3\times10^{-3}$ at $\Sigma H^4=4/27\pm10^{-3}$). The shear estimate is the small anisotropy limit and does not include the curvature coupling of a full Bianchi IX treatment. A free thermal graviton gas at the de Sitter temperature $T=H/2\pi$ has $\rho=H^4/(240\pi^2)$ against $\rho_v=3H^2M_p^2$, with $M_p=m_{\rm pl}/\sqrt{8\pi}$, so $\rho/\rho_v=H^2/(720\pi^2M_p^2)\simeq2\times10^{-19}$ for $H=10^{11}$ GeV, far below the radiation limit.

\section{Gravitons on the three sphere}
In global de Sitter space $a=1/(H\cos\eta)$ with $\eta\in(-\pi/2,\pi/2)$, so $\mathcal H=\tan\eta$ and $a''/a=2\sec^2\eta-1$. Write the metric as $a^2[-\dd\eta^2+(\gamma_{ij}+h_{ij})\dd x^i\dd x^j]$ with $h_{ij}$ transverse and traceless to first order. With $\omega=\ln a$ the conformal transformation gives $\tilde G_{\mu\nu}=\hat G_{\mu\nu}-2\hat\nabla_\mu\hat\nabla_\nu\omega+2\hat\nabla_\mu\omega\hat\nabla_\nu\omega+\hat g_{\mu\nu}(2\hat\Box\omega+(\hat\nabla\omega)^2)$ in four dimensions, where $\hat g=-\dd\eta^2+(\gamma+h)$. For the spatial components $\hat\Gamma^0_{ij}=\tfrac12h'_{ij}$ gives $\hat\nabla_i\hat\nabla_j\omega=-\tfrac12\mathcal Hh'_{ij}$, $\hat\Box\omega$ has no first order part for a traceless perturbation, and $\hat R_{ij}={}^{(3)}R_{ij}+\tfrac12h''_{ij}$ at first order. On a constant curvature space $K$ the Lichnerowicz operator gives for a transverse traceless perturbation $\delta\,{}^{(3)}R_{ij}=\tfrac12(-\nabla^2h_{ij}+6Kh_{ij})$ and $\delta R=0$. Using the background spatial equation $2\mathcal H'+\mathcal H^2=\Lambda a^2-K$, the first order equation is
\begin{equation}
\delta(\tilde G_{ij}+\Lambda\tilde g_{ij})=\tfrac12\left[h_{ij}''+2\mathcal Hh_{ij}'+(-\nabla^2+2K)h_{ij}\right]=0 ,
\end{equation}
and since $-\nabla^2$ has eigenvalue $n^2-3$ on transverse traceless harmonics of $S^3$, which have degeneracy $2(n^2-4)$ and $n\ge3$, the mode equation is $h''+2\mathcal Hh'+(n^2-1)h=0$. We checked this independently for $n=3$, where the transverse traceless harmonics are the constant coefficient traceless tensors in the left invariant frame of $S^3=SU(2)$, because $\nabla_{E_a}E_b=\epsilon_{abc}E_c$ gives $(\nabla\cdot T)_b=E_aT_{ab}=0$. Substituting $\dd s^2=a^2\{-\dd\eta^2+\tfrac14[(1+\varepsilon f)\sigma_1^2+(1-\varepsilon f)\sigma_2^2+\sigma_3^2]\}$ with the left invariant forms in Euler angles into the exact Einstein tensor with $\Lambda=3H^2$ gives $E_{\mu\nu}=0$ at zeroth order, and at first order $\partial_\varepsilon E_{\theta\theta}=\tfrac18[f''+2\tan\eta f'+8f]\cos2\psi$, with all ten components proportional to the same bracket. The mode equation at $n=3$, including the curvature term $n^2-1=8$, is therefore confirmed.

With $u=ah$ the equation becomes
\begin{equation}
u''+\left(n^2-2\sec^2\eta\right)u=0 ,
\label{eq:pt}
\end{equation}
which is of P\"oschl and Teller type. Substituting $u=e^{-in\eta}(1+ic\tan\eta/n)$ leaves a residual proportional to $(c-1)$, so $c=1$, and the Wronskian $i(1-n^{-2})$ fixes the normalisation,
\begin{align}
u_n&=\frac{e^{-in\eta}}{\sqrt{2n(1-n^{-2})}}\Big(1+\frac{i\tan\eta}n\Big),\label{eq:modes}\\
|u_n|^2&=\frac{n^2+\tan^2\eta}{2n(n^2-1)},\qquad |h_n|^2\to\frac{H^2}{2n(n^2-1)} .\label{eq:amp}
\end{align}
Numerical integration of Eq.~(\ref{eq:pt}) from $\eta=-1.2$ to $1.2$ with the exact initial data reproduces the closed form to $2.6\times10^{-13}$, $3.7\times10^{-13}$ and $3.5\times10^{-13}$ for $n=3,5,10$. The late time expansion $h_n=h_\infty[1+\tfrac12(n^2-1)\delta^2+\dots]$, $\delta=\pi/2-\eta$, reproduces the Fefferman and Graham structure of asymptotically de Sitter vacuum solutions, $g=(H\tau)^{-2}[-\dd\tau^2+g_{(0)}+\tau^2g_{(2)}+\dots]$ with $g_{(2)ij}=R_{ij}-\tfrac14Rg_{(0)ij}$: for $g_{(0)}=\tfrac14(\gamma+\chi)$ both the exact modes and the curvature of $g_{(0)}$ give $g_{(2)}^{(1)}=\tfrac12n^2\chi$ (with $\tau=\tan(\delta/2)$), which checks the modes and the curvature term by a second route.

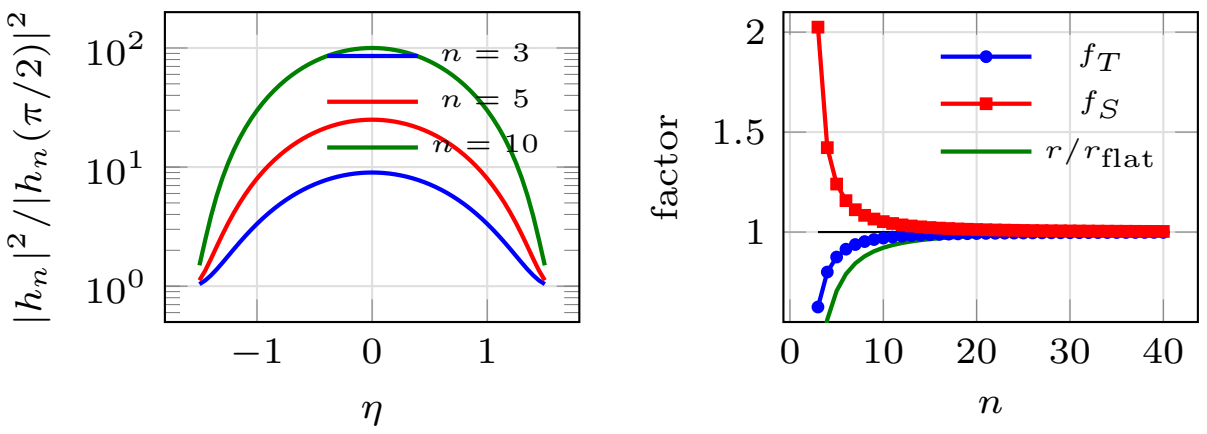
\begin{figure}[t]
\centering
\begin{tikzpicture}
\begin{groupplot}[group style={group size=2 by 1,horizontal sep=1.35cm},width=0.5\columnwidth,height=0.42\columnwidth]
\nextgroupplot[xlabel={$\eta$},ylabel={$|h_n|^2/|h_n(\pi/2)|^2$},ymode=log,legend pos=north east,ymin=0.5,ymax=200]
\addplot[blue,thick] coordinates {(-1.5,1.04003) (-1.45,1.11617) (-1.4,1.23111) (-1.35,1.38371) (-1.3,1.57244) (-1.25,1.79543) (-1.2,2.05043) (-1.15,2.3349) (-1.1,2.646) (-1.05,2.98062) (-1,3.33541) (-0.95,3.70684) (-0.9,4.09119) (-0.85,4.48462) (-0.8,4.8832) (-0.75,5.28295) (-0.7,5.67987) (-0.65,6.07) (-0.6,6.44943) (-0.55,6.81438) (-0.5,7.16121) (-0.45,7.48644) (-0.4,7.78683) (-0.35,8.05937) (-0.3,8.30134) (-0.25,8.51033) (-0.2,8.68424) (-0.15,8.82135) (-0.1,8.92027) (-0.05,8.98002) (0,9) (0.05,8.98002) (0.1,8.92027) (0.15,8.82135) (0.2,8.68424) (0.25,8.51033) (0.3,8.30134) (0.35,8.05937) (0.4,7.78683) (0.45,7.48644) (0.5,7.16121) (0.55,6.81438) (0.6,6.44943) (0.65,6.07) (0.7,5.67987) (0.75,5.28295) (0.8,4.8832) (0.85,4.48462) (0.9,4.09119) (0.95,3.70684) (1,3.33541) (1.05,2.98062) (1.1,2.646) (1.15,2.3349) (1.2,2.05043) (1.25,1.79543) (1.3,1.57244) (1.35,1.38371) (1.4,1.23111) (1.45,1.11617) (1.5,1.04003)};
\addplot[red,thick] coordinates {(-1.5,1.12009) (-1.45,1.3485) (-1.4,1.69333) (-1.35,2.15113) (-1.3,2.71733) (-1.25,3.38628) (-1.2,4.15128) (-1.15,5.00469) (-1.1,5.93799) (-1.05,6.94185) (-1,8.00624) (-0.95,9.12053) (-0.9,10.2736) (-0.85,11.4539) (-0.8,12.6496) (-0.75,13.8488) (-0.7,15.0396) (-0.65,16.21) (-0.6,17.3483) (-0.55,18.4432) (-0.5,19.4836) (-0.45,20.4593) (-0.4,21.3605) (-0.35,22.1781) (-0.3,22.904) (-0.25,23.531) (-0.2,24.0527) (-0.15,24.464) (-0.1,24.7608) (-0.05,24.94) (0,25) (0.05,24.94) (0.1,24.7608) (0.15,24.464) (0.2,24.0527) (0.25,23.531) (0.3,22.904) (0.35,22.1781) (0.4,21.3605) (0.45,20.4593) (0.5,19.4836) (0.55,18.4432) (0.6,17.3483) (0.65,16.21) (0.7,15.0396) (0.75,13.8488) (0.8,12.6496) (0.85,11.4539) (0.9,10.2736) (0.95,9.12053) (1,8.00624) (1.05,6.94185) (1.1,5.93799) (1.15,5.00469) (1.2,4.15128) (1.25,3.38628) (1.3,2.71733) (1.35,2.15113) (1.4,1.69333) (1.45,1.3485) (1.5,1.12009)};
\addplot[green!50!black,thick] coordinates {(-1.5,1.49537) (-1.45,2.43757) (-1.4,3.85999) (-1.35,5.74843) (-1.3,8.08401) (-1.25,10.8434) (-1.2,13.999) (-1.15,17.5193) (-1.1,21.3692) (-1.05,25.5101) (-1,29.9007) (-0.95,34.4972) (-0.9,39.2535) (-0.85,44.1222) (-0.8,49.0546) (-0.75,54.0015) (-0.7,58.9134) (-0.65,63.7412) (-0.6,68.4367) (-0.55,72.953) (-0.5,77.245) (-0.45,81.2697) (-0.4,84.987) (-0.35,88.3597) (-0.3,91.3541) (-0.25,93.9403) (-0.2,96.0925) (-0.15,97.7892) (-0.1,99.0133) (-0.05,99.7527) (0,100) (0.05,99.7527) (0.1,99.0133) (0.15,97.7892) (0.2,96.0925) (0.25,93.9403) (0.3,91.3541) (0.35,88.3597) (0.4,84.987) (0.45,81.2697) (0.5,77.245) (0.55,72.953) (0.6,68.4367) (0.65,63.7412) (0.7,58.9134) (0.75,54.0015) (0.8,49.0546) (0.85,44.1222) (0.9,39.2535) (0.95,34.4972) (1,29.9007) (1.05,25.5101) (1.1,21.3692) (1.15,17.5193) (1.2,13.999) (1.25,10.8434) (1.3,8.08401) (1.35,5.74843) (1.4,3.85999) (1.45,2.43757) (1.5,1.49537)};
\legend{$n=3$,$n=5$,$n=10$}
\nextgroupplot[xlabel={$n$},ylabel={factor},ymin=0.55,ymax=2.1,legend pos=north east]
\addplot[blue,thick,mark=*,mark size=0.8pt] coordinates {(3,0.625) (4,0.8) (5,0.875) (6,0.914286) (7,0.9375) (8,0.952381) (9,0.9625) (10,0.969697) (11,0.975) (12,0.979021) (13,0.982143) (14,0.984615) (15,0.986607) (16,0.988235) (17,0.989583) (18,0.990712) (19,0.991667) (20,0.992481) (21,0.993182) (22,0.993789) (23,0.994318) (24,0.994783) (25,0.995192) (26,0.995556) (27,0.995879) (28,0.996169) (29,0.996429) (30,0.996663) (31,0.996875) (32,0.997067) (33,0.997243) (34,0.997403) (35,0.997549) (36,0.997683) (37,0.997807) (38,0.997921) (39,0.998026) (40,0.998124)};
\addplot[red,thick,mark=square*,mark size=0.8pt] coordinates {(3,2.025) (4,1.42222) (5,1.24008) (6,1.15714) (7,1.11157) (8,1.0836) (9,1.0651) (10,1.05219) (11,1.04281) (12,1.03576) (13,1.03034) (14,1.02607) (15,1.02264) (16,1.01986) (17,1.01756) (18,1.01563) (19,1.01401) (20,1.01263) (21,1.01145) (22,1.01042) (23,1.00953) (24,1.00874) (25,1.00805) (26,1.00744) (27,1.0069) (28,1.00641) (29,1.00598) (30,1.00558) (31,1.00523) (32,1.0049) (33,1.00461) (34,1.00434) (35,1.0041) (36,1.00387) (37,1.00366) (38,1.00347) (39,1.0033) (40,1.00313)};
\addplot[green!50!black,thick] coordinates {(3,0.308642) (4,0.5625) (5,0.7056) (6,0.790123) (7,0.843399) (8,0.878906) (9,0.903673) (10,0.9216) (11,0.934977) (12,0.945216) (13,0.953223) (14,0.9596) (15,0.96476) (16,0.968994) (17,0.97251) (18,0.975461) (19,0.977962) (20,0.9801) (21,0.981942) (22,0.983539) (23,0.984934) (24,0.986159) (25,0.987241) (26,0.988201) (27,0.989056) (28,0.989822) (29,0.99051) (30,0.991131) (31,0.991693) (32,0.992203) (33,0.992667) (34,0.993092) (35,0.99348) (36,0.993837) (37,0.994165) (38,0.994468) (39,0.994747) (40,0.995006)};
\addplot[black] coordinates {(3,1) (40,1)};
\legend{$f_T$,$f_S$,$r/r_{\rm flat}$}
\end{groupplot}
\end{tikzpicture}
\caption{Left: tensor mode amplitude relative to its late time value, symmetric in $\eta$. Right: the tensor factor $f_T$ of Eq.~(\ref{eq:spec}), the scalar factor $f_S$ of Eq.~(\ref{eq:fS}), and their ratio $r/r_{\rm flat}=(1-4/n^2)^2$.}
\label{fig:tensor}
\end{figure}

Since $\tan(-\eta)=-\tan\eta$, $u_n(-\eta)=u_n(\eta)^*$, so the Wightman function $W(\eta,\eta')=\sum u_n(\eta)u_n^*(\eta')$ obeys $W(-\eta',-\eta)=W(\eta,\eta')$ and the state is invariant under antiunitary time reflection about the neck. Expectation values of local quadratic operators with an even number of time derivatives are therefore even in $\eta$, and the graviton contribution to the effective source has the symmetry assumed in Sec.~III. The sum over a multiplet of $T_{ij}T^{ij*}$ is $SO(4)$ invariant, hence constant and equal to the degeneracy over the volume $2\pi^2$, which gives the tensor spectrum per logarithmic interval
\begin{equation}
\Delta_h^2(n)=\frac{16}{\pi}\frac{H^2}{m_{\rm pl}^2}\,f_T(n),\qquad f_T(n)=\frac{n^2-4}{n^2-1},
\label{eq:spec}
\end{equation}
where the prefactor is the flat value of Refs.~\cite{IWI2,IWI5}. The factor is $0.625$ at $n=3$ and $0.99$ at $n=18$ (Fig.~\ref{fig:tensor}). Summing harmonics up to $n_{\max}\simeq e^{N_{\rm tot}}$, with $(n^2-4)/[n(n^2-1)]=4/n-\tfrac32/(n-1)-\tfrac32/(n+1)$, the variance is $\langle h_{ij}h^{ij}\rangle=\Delta_{h,\rm flat}^2(\ln n_{\max}-1.17)$, which is $2\times10^{-14}$ at $N_{\rm tot}=61$ and $4\times10^{-14}$ at $N_{\rm tot}=114$ for $H=10^{11}$ GeV, so the tensor field is a small perturbation of the neck throughout.

\section{The zero shear scalar potential on the three sphere}
In the scenario there are no first order scalars, and in vacuum the second order scalar sector is algebraic at every instant \cite{IWI5}. With scalar potentials $\Phi,\Psi$ in the longitudinal gauge and $\mathcal Q_{\mu\nu}$ the graviton bilinear part of the second order Einstein tensor, the equations on a background of curvature $K$ are, up to the common normalisation of the source,
\begin{align}
(\nabla^2+3K)\Phi-3\mathcal H(\Phi'+\mathcal H\Psi)&\propto\mathcal Q_{00},\label{eq:c00}\\
\partial_i(\Phi'+\mathcal H\Psi)&\propto\mathcal Q_{0i},\label{eq:c0i}\\
(\nabla_i\nabla_j-\tfrac13\gamma_{ij}\nabla^2)(\Phi-\Psi)&\propto\mathcal Q^{\rm STF}_{ij}.\label{eq:cij}
\end{align}
Equations (\ref{eq:c00}) and (\ref{eq:c0i}) combine into a Poisson equation for $\Phi$ with the source $\mathcal Q_{00}+3\mathcal H\nabla^{-2}\nabla^i\mathcal Q_{0i}$, and Eq.~(\ref{eq:cij}) fixes $\Phi-\Psi$. In the conformally static form $\hat g=-\dd\eta^2+(\gamma+h)$ one finds $\tilde G_{0i}=\hat G_{0i}$, since $\hat\nabla_0\hat\nabla_i\omega=0$, so $\mathcal Q_{0i}\propto h'\nabla h$ vanishes linearly in $\delta$ because $h_n'\propto\cos\eta$ in Eq.~(\ref{eq:modes}); and $\mathcal Q_{00}$ contains only $\mathcal Hhh'$, gradient terms and $h'h'$, all finite as $\delta\to0$. For the exact modes the source components are therefore analytic in $\delta$, the Poisson equation is regular because $n^2-4\ne0$ for the harmonics that are sourced, and $\Phi=\Phi_\infty+O(\delta)$ with finite $\Phi'$. Equation~(\ref{eq:c0i}) then gives $\Psi=[\tfrac12\nabla^{-2}\nabla^i\mathcal Q_{0i}-\Phi']/\mathcal H=O(\delta)$, because $\mathcal H=\tan\eta\simeq1/\delta$. The potential $\Psi$ thus tends to zero at late times on the three sphere, exactly as in the flat case \cite{IWI1,IWI5}, so that at late times the zero shear potential equals $\Phi-\Psi$, which is fixed by the traceless constraint alone.

Applying $\nabla^i\nabla^j$ to Eq.~(\ref{eq:cij}) on $S^3$ gives $\tfrac23\nabla^2(\nabla^2+3)(\Phi-\Psi)\propto\nabla^i\nabla^j\mathcal Q^{\rm STF}_{ij}$. On scalar harmonics of level $N$, $-\nabla^2=N^2-1$, and we verified symbolically on the zonal harmonics $\sin(N\chi)/\sin\chi$ that $\nabla^i\nabla^j\nabla_i\nabla_jf=(N^2-1)(N^2-3)f$ and that the traceless double divergence of $\nabla_i\nabla_jf$ equals $\tfrac23(N^2-1)(N^2-4)f$ for $N=3,\dots,6$; the same identity follows from the representation matrices of $SU(2)$ for every $N$ tested up to $8$. The levels $N=1,2$ are not sourced, since a traceless source integrates to zero against $\nabla_i\nabla_jY=-\gamma_{ij}Y$. In flat space the same inversion gives $\Phi-\Psi=3k_ik_j(\mathcal Q^{ij}-\tfrac13\delta^{ij}\mathcal Q)/k^4$, the form of Ref.~\cite{IWI5}.

The spectrum is dominated by the ultraviolet. The graviton stress at fixed time is a local bilinear controlled by the shortest frozen modes, so on large scales it behaves as white noise and the zero shear potential is its Poisson potential, which gives $\Delta_\zeta^2=\Delta_h^4x_{\max}/20$ with $x_{\max}$ the largest ratio of internal to external wavenumber \cite{IWI5}, held fixed for every scale as in Refs.~\cite{IWI2,IWI4,IWI5}. The local term $\chi_{ij}\chi_{ij}/12$ in the curvature is infrared dominated and negligible against an enhancement of order $x_{\max}$. For a local isotropic source the low harmonics of $\mathcal Q^{\rm STF}_{ij}$ have covariance $\beta\,\Pi_{ij,kl}\,\delta(x,y)$, where $\Pi$ projects onto traceless symmetric tensors and is the only invariant of this type. The variance of its double divergence is then $\beta$ times the eigenvalue of $(\nabla_i\nabla_j-\tfrac13\gamma_{ij}\nabla^2)^\dagger(\nabla_i\nabla_j-\tfrac13\gamma_{ij}\nabla^2)$ on scalars, which is $\tfrac23(N^2-1)(N^2-4)$, so the power of $\Phi-\Psi$ is proportional to $1/[(N^2-1)(N^2-4)]$ in place of the flat $1/k^4$. A white noise scalar has $\Delta^2=N^3P/2\pi^2$ in both geometries, since the degeneracy $N^2$ and the volume $2\pi^2$ reproduce the flat measure. The ratio to the flat result at the same cutoff ratio is therefore
\begin{equation}
\frac{\Delta^2_{\zeta}(n)}{\Delta^2_{\zeta,\rm flat}}=f_S(n)=\frac{n^4}{(n^2-1)(n^2-4)}=1+\frac5{n^2}+\dots,
\label{eq:fS}
\end{equation}
which is $2.03$ at $n=3$, $1.24$ at $n=5$ and $1.016$ at $n=18$, up to corrections of order $n/n_{\max}$.

We tested this by constructing the exact transverse traceless harmonics. Realise $S^3$ as $SU(2)$ with the left invariant orthonormal frame, $[E_a,E_b]=2\epsilon_{abc}E_c$, $\nabla_{E_a}E_b=\epsilon_{abc}E_c$. Scalar harmonics are the matrix elements $\rho^j_{MM'}$ with $N=2j+1$ and $E_a\rho^j=\rho^j(-2iJ_a)$, so that $-\nabla^2$ has eigenvalue $N^2-1$. Tensor fields are $T_{ab}=\sum\rho^j_{MM'}c_{M'}^{(s)}e^{(s)}_{ab}$ with $e^{(s)}$ an orthonormal basis of traceless symmetric matrices, and $\nabla_cT_{ab}=E_cT_{ab}-\epsilon_{cad}T_{db}-\epsilon_{cbd}T_{ad}$. The transverse traceless harmonics are the extremal channels $J=j\pm2$ of the coupling of the right index to the spin two frame index, with levels $n=2j-1$ and $n=2j+3$, since the rough Laplacian has eigenvalue $-[2j(j+1)+2J(J+1)-6]=-(n^2-3)$ on them. We confirmed that these subspaces are annihilated by the divergence (residual below $6\times10^{-14}$) and have dimension $n^2-4$ per chirality for $j\le4$. A real Gaussian field with the late time spectrum of Eq.~(\ref{eq:amp}) was generated from all harmonics with $n\le n_{\rm cut}$, with complex coefficients and $\sqrt2\,\mathrm{Re}$; its variance $\langle\chi_{ab}\chi_{ab}\rangle$ matches the mode sum (0.07981 against 0.07976 at $n_{\rm cut}=15$). The source was evaluated pointwise on a quadrature grid that is exact for the band limit of the integrand, and the harmonic coefficient of the double divergence of its traceless part is obtained exactly by two integrations by parts, $S_{N,MM'}=\int\dd V\,(\nabla_a\nabla_bY^*_{N,MM'})^{\rm STF}\Sigma_{ab}$. For $\Sigma_{ij}=\nabla_i\chi_{ab}\nabla_j\chi_{ab}$, a local two derivative bilinear of the class of the graviton stress, we computed $R_N=\langle|S_N|^2\rangle/[\tfrac23(N^2-1)(N^2-4)]$ for $n_{\rm cut}=11,15,19,23$ with $600,150,220,105$ realisations.

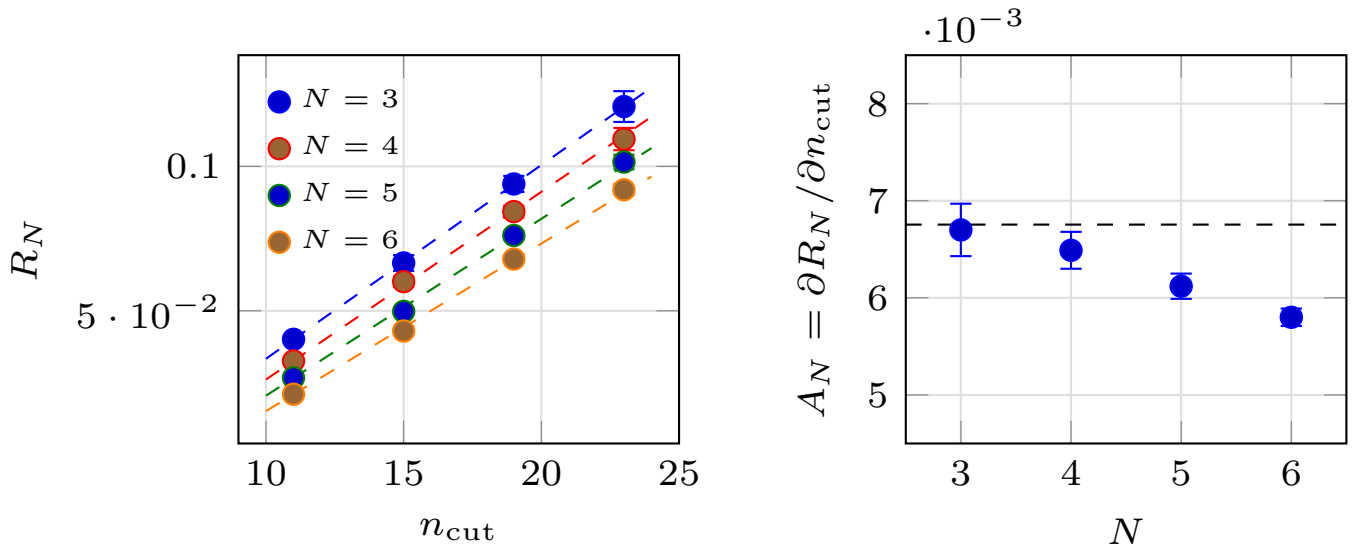
\begin{figure}[t]
\centering
\begin{tikzpicture}
\begin{groupplot}[group style={group size=2 by 1,horizontal sep=1.5cm},width=0.52\columnwidth,height=0.48\columnwidth]
\nextgroupplot[xlabel={$n_{\rm cut}$},ylabel={$R_N$},legend pos=north west,xmin=9,xmax=25]
\addplot+[only marks,mark=*,blue,error bars/.cd,y dir=both,y explicit] coordinates {(11,0.04014) +- (0,0.00082) (15,0.06656) +- (0,0.00273) (19,0.09390) +- (0,0.00279) (23,0.12069) +- (0,0.00532)};
\addplot[blue,dashed] coordinates {(10,0.03342) (24,0.12727)};
\addplot+[only marks,mark=*,red,error bars/.cd,y dir=both,y explicit] coordinates {(11,0.03265) +- (0,0.00051) (15,0.06010) +- (0,0.00186) (19,0.08434) +- (0,0.00201) (23,0.10944) +- (0,0.00386)};
\addplot[red,dashed] coordinates {(10,0.02622) (24,0.11714)};
\addplot+[only marks,mark=*,green!50!black,error bars/.cd,y dir=both,y explicit] coordinates {(11,0.02681) +- (0,0.00033) (15,0.04979) +- (0,0.00123) (19,0.07608) +- (0,0.00145) (23,0.10149) +- (0,0.00253)};
\addplot[green!50!black,dashed] coordinates {(10,0.02063) (24,0.10632)};
\addplot+[only marks,mark=*,orange,error bars/.cd,y dir=both,y explicit] coordinates {(11,0.02114) +- (0,0.00022) (15,0.04301) +- (0,0.00083) (19,0.06791) +- (0,0.00097) (23,0.09188) +- (0,0.00195)};
\addplot[orange,dashed] coordinates {(10,0.01529) (24,0.09648)};
\legend{$N=3$,,$N=4$,,$N=5$,,$N=6$,}

\nextgroupplot[xlabel={$N$},ylabel={$A_N=\partial R_N/\partial n_{\rm cut}$},xmin=2.5,xmax=6.5,ymin=0.0045,ymax=0.0085]
\addplot+[only marks,mark=*,blue,error bars/.cd,y dir=both,y explicit] coordinates {(3,0.00670) +- (0,0.00027) (4,0.00649) +- (0,0.00019) (5,0.00612) +- (0,0.00013) (6,0.00580) +- (0,0.00009)};
\addplot[black,dashed] coordinates {(2.5,0.0067547) (6.5,0.0067547)};
\end{groupplot}
\end{tikzpicture}
\caption{Left: $R_N=\langle|S_N|^2\rangle/[\tfrac23(N^2-1)(N^2-4)]$ against the cutoff, with linear fits. Right: the slopes $A_N$ against the flat white noise expectation $1/(15\pi^2)$ (dashed).}
\label{fig:s3}
\end{figure}

The quantity $R_N$ is linear in $n_{\rm cut}$ for each $N$, the signature of the ultraviolet dominance ($\chi^2$ per degree of freedom $0.01$, $0.36$, $0.87$, $1.5$ for $N=3,\dots,6$), and its slope is $A_N=0.00670\pm0.00027$, $0.00649\pm0.00019$, $0.00612\pm0.00013$, $0.00580\pm0.00009$ (Fig.~\ref{fig:s3}). The flat space white noise value follows from $\langle\Sigma^{\rm STF}_{ij}\Sigma^{\rm STF}_{kl}\rangle=c\,(\delta_{ik}\delta_{jl}+\delta_{il}\delta_{jk}-\tfrac23\delta_{ij}\delta_{kl})\delta^3$ with $c=p_{\max}/(30\pi^2)$ for the spectrum $P(p)=1/p^3$ of the variance $1/2\pi^2$ per logarithmic interval, which gives $R_N=2c$ and so $A=1/(15\pi^2)=0.006755$. The measured slope agrees with it at $N=3$ to $1\%$ (within the $4\%$ error) and falls below it by $4\%$, $9\%$ and $14\%$ at $N=4,5,6$, the size expected for finite cutoff corrections of relative order $N^2/n_{\rm cut}^2$ at $n_{\rm cut}\le23$. Were the double divergence to carry the flat eigenvalue $\tfrac23N^4$ with the same amplitude, $\langle|S_3|^2\rangle$ would be a factor $2.03$ larger than measured. A second bilinear, $\nabla_a\chi_{ib}\nabla_a\chi_{jb}$, has $R_N$ in the ratio $0.22$, $0.21$, $0.21$, $0.20$, $0.19$, $0.19$ to the first for $N=3,\dots,8$ at $n_{\rm cut}=15$, against the flat expectation $0.25$ that follows from the polarisation sums. The bilinear $\nabla_i\chi_{ab}\nabla_a\chi_{jb}$, whose ultraviolet part vanishes by transversality, has less than $3\%$ of the power of the first, rising with $N$ as expected for a source without ultraviolet support. These checks establish on the exact harmonics that the double divergence of an ultraviolet dominated local source carries the eigenvalue $\tfrac23(N^2-1)(N^2-4)$ with the flat amplitude, which is the content of Eq.~(\ref{eq:fS}).

The conversion of the zero shear potential to the conserved curvature after the exit uses the clock that holds each scale on zero shear time for a window of $N_w$ e-folds \cite{IWI5}. For scales far outside the horizon the evolution of each patch is that of a Friedmann universe with its own local curvature, the conserved curvature is the perturbation of the number of e-folds between the exit slice and a slice of uniform density, and this depends on the local state of the patch and not on the harmonic index. Spatial curvature enters only through $K/(aH)^2$, which is the same for every mode and at the exit equals $e^{-2N_{\rm tot}}$, so Eq.~(\ref{eq:fS}) carries over to the physical curvature spectrum. Together with Eq.~(\ref{eq:spec}) it gives the primordial tensor to scalar ratio $r(n)=r_{\rm flat}f_T/f_S=r_{\rm flat}(1-4/n^2)^2$.

\section{Curvature, e-folds and the quantum lifetime}
Let $a_nH_n=1$, $N_{\rm tot}=\ln(a_e/a_n)$ and $N_{\rm hor}=\ln[a_eH_e/(a_0H_0)]$. Since $a_eH_e=\sqrt{F(a_e)}$ and $a_0H_0=a_eH_ee^{-N_{\rm hor}}$, the curvature parameter satisfies exactly
\begin{equation}
\Omega_{k0}=e^{2N_{\rm hor}}/F(a_e).
\label{eq:id}
\end{equation}
The NEC gives $\rho\le\rho_n$, hence $F(a_e)\le e^{2N_{\rm tot}}-1$ and
\begin{equation}
N_{\rm tot}\ge\tfrac12\ln\!\big(1+e^{2N_{\rm hor}}/\Omega_{k0}\big)\simeq N_{\rm hor}+\tfrac12\ln(1/\Omega_{k0}),
\label{eq:ntot}
\end{equation}
whatever the depletion of the vacuum energy. With instantaneous reheating, $\rho_e=3H_e^2M_p^2$, $T_{\rm rh}=[30\rho_e/(\pi^2g_*)]^{1/4}$ with $g_*=106.75$, and $N_{\rm hor}=\ln[(T_0/T_{\rm rh})(g_{s0}/g_*)^{1/3}H_e/H_0]$ with $T_0=2.7255$ K, $g_{s0}=3.909$ and $H_0=67.4$ km/s/Mpc, one finds $N_{\rm hor}=57.12$, $58.27$, $59.43$ and $60.58$ for $H_e=10^{10},\dots,10^{13}$ GeV, and $T_{\rm rh}=2.67\times10^{14}$ GeV at $10^{11}$ GeV. At the pivot scale $0.05\,\mathrm{Mpc}^{-1}$ the number is smaller by $\ln222.4=5.40$, so $52.87$ at $10^{11}$ GeV, consistent with the instantaneous reheating value $N_{\rm obs}\simeq53$ at $H\simeq10^{11}$ GeV of Ref.~\cite{IWI2}. With $\Omega_{k0}<0.0030$, Eq.~(\ref{eq:ntot}) gives $N_{\rm tot}\ge61.18$. Depletion of the vacuum energy before the end of inflation lowers $\rho$ below its neck value and raises the requirement: for the closed form background above $F(a_e)\simeq(1+\kappa)x_e^{2-g}$ and $N_{\rm tot}=[2N_{\rm hor}+\ln(1/\Omega_{k0})-\ln(1+\kappa)]/(2-g)=61.72$ for $g=0.0175$.

The quantum break time of de Sitter space, $t_q=m_{\rm pl}^2/(\mathcal N_{\rm sp}H^3)$ \cite{Dvali}, limits the duration of the classical phase to $N_{\rm tot}<m_{\rm pl}^2/(\mathcal N_{\rm sp}H^2)$ \cite{IWI2}. The closed completion raises the lower limit on $N_{\rm tot}$ from the observed e-folds to $61.2$, so at $H=10^{11}$ GeV, where $m_{\rm pl}^2/H^2=1.49\times10^{16}$, the number of light species is limited to $\mathcal N_{\rm sp}\le2.4\times10^{14}$, compared with $3\times10^{14}$ for $N_{\rm obs}=53$ in Ref.~\cite{IWI2}. The tilt requires $\mathcal N_{\rm sp}=C_q^{-1}\epsilon\,m_{\rm pl}^2/H^2=1.3\times10^{14}$ for $C_q=1$ \cite{IWI4}, a fraction $\epsilon N_{\rm tot}=0.54$ of that limit at $N_{\rm tot}=61.2$. The same lifetime argument with a constant drift gives $N_{\rm tot}\le C_q/\epsilon=114\,C_q$, and including the decay of the drift with the cumulative prescription of Ref.~\cite{IWI4} lowers this to $(1/2\epsilon_*+N_*)(1-e^{-2C_q})=95$ for $C_q=1$. For an order one depletion coefficient the closed completion therefore confines the duration to about $61\lesssim N_{\rm tot}\lesssim95$ to $114$, with $\mathcal N_{\rm sp}\lesssim1.3\times10^{14}$ to $2.4\times10^{14}$. The closed completion requires $\Omega_{k0}>0$, so a robust measurement of an open universe ($\Omega_K>0$) would exclude it. Table~\ref{tab:num} collects the numerical values.

\begin{table}[t]
\caption{Numerical quantities ($H_e=10^{11}$ GeV).}
\label{tab:num}
\begin{ruledtabular}
\begin{tabular}{lc}
Quantity & Value\\
\hline
$T_{\rm rh}$ & $2.67\times10^{14}$ GeV\\
$N_{\rm hor}$ (pivot) & 58.27 (52.87)\\
$\Omega_{k0}$, closed side, 95\% & $<0.0030$\\
$N_{\rm tot}$ bound, any depletion & 61.18\\
$N_{\rm tot}$ bound, $g=0.0175$ & 61.72\\
Criterion value of Eq.~(\ref{eq:crit}) & 0.771\\
Completeness lost at $\Omega_{k0}$ & 1.05\\
Radiation limit $\rho_r/\rho_v$ & 1/4\\
Shear limit $\Sigma H^4$ & 4/27\\
Graviton gas $\rho/\rho_v$ & $2.4\times10^{-19}$\\
Tensor variance, $N_{\rm tot}=61$ (114) & $2.0\times10^{-14}$ ($3.9\times10^{-14}$)\\
$\mathcal N_{\rm sp}^{\max}$ at $N_{\rm tot}=61.18$ & $2.4\times10^{14}$\\
$\mathcal N_{\rm sp}$ required by the tilt ($C_q=1$) & $1.3\times10^{14}$\\
$N_{\rm tot}$ upper bound ($C_q=1$) & 95 to 114\\
$A_3$ measured, flat $1/(15\pi^2)$ & 0.00670(27), 0.006755\\
\end{tabular}
\end{ruledtabular}
\end{table}

\section{Conclusions}
Inflation without an inflaton, formulated on a flat or open background that respects the null energy condition, has a past boundary at finite affine distance, and the bound of Eq.~(\ref{eq:bound}) is exact for the drifting background of the scenario. A closed completion with a de Sitter neck is complete with curvature bounded by $2/a_n^2$ under the dominant energy condition provided the expansion never stops, and for a neck symmetric under time reflection the initial singularity exists exactly when a final one does, which the observed matter and cosmological constant exclude with a margin of about 250. The graviton modes on the three sphere are exact and even in conformal time, so the reflection symmetry of the neck is realised by the fluctuations that source the scalar sector, and the closed geometry multiplies the tensor spectrum by $(n^2-4)/(n^2-1)$ and the zero shear scalar spectrum by $n^4/[(n^2-1)(n^2-4)]$, with the potential $\Psi$ vanishing at late times as in the flat case and the scaling confirmed on exact harmonics with the flat amplitude. Curvature data and the quantum break time of de Sitter space confine the duration of the de Sitter phase to about 61 to 95 or 114 e-folds, and the closed completion requires a positive curvature parameter. The ingredients that are known, namely the incompleteness of flat and open geometries and the completeness of closed de Sitter space, are here brought into one chain with the quantitative statements for the scenario.

\end{document}